\documentclass[11pt]{article}
\usepackage[margin=0.8in]{geometry}
\usepackage{amsmath,amssymb,amsthm}
\usepackage{xcolor}
\usepackage{placeins}
\usepackage[hidelinks]{hyperref}
\usepackage{titling}
\newtheorem{theorem}{Theorem}
\newtheorem{claim}{Claim}
\newtheorem{corollary}[theorem]{Corollary}

\newcommand{\perm}{\operatorname{perm}}
\newcommand{\vars}{\operatorname{vars}}
\newcommand{\dDNNF}{\ensuremath{\mathrm{d\text{-}DNNF}}}

\title{DNFs and d-Ds are Superpolynomially Separated}
\author{Timothy van Bremen\\Nanyang Technological University
\and Yash Pote\\National University of Singapore}
\date{}

\begin{document}
\maketitle

\begin{abstract}
We observe that the arithmetic circuit lower bound used to prove the recent 	$\mathrm{VP}\ne\mathrm{VNP}$ result~\cite{vpvnp} allows us to construct a family of DNFs whose d-Ds require superpolynomial size. When taken together with earlier results~\cite{bcms,cc20,vdbneg}, this makes all succinctness comparisons in the knowledge compilation map of Darwiche and Marquis~\cite[Table~3]{dm}---some of which were originally conditional on the polynomial hierarchy ($\mathrm{PH}$) not collapsing---unconditional.
\end{abstract}

\section{Introduction}
In this short note, we close a long-standing gap in the knowledge compilation literature by showing that DNFs and d-Ds are superpolynomially separated.
\begin{theorem}\label{thm:main}
For $n\ge2$, let $X=(x_{ij})$ be an $n\times n$ matrix of Boolean variables and define the DNF
\begin{align*}
R_n(X)&=\bigvee_{i=1}^{n}\,\bigwedge_{j=1}^{n}x_{ij}
\;\vee\;\bigvee_{j=1}^{n}\,\bigwedge_{i=1}^{n}x_{ij}.
\end{align*}
There is a constant $c>0$ such that, for all sufficiently large $n$, every d-D computing $R_n$ has at least $n^{c(\log n)^{1/3}}$ gates.
\end{theorem}
\noindent Notice that Theorem~\ref{thm:main} gives an unconditional superpolynomial separation between DNF and d-D, and therefore also from \dDNNF{}. Intuitively, the separating DNF function $R_n$ accepts exactly the matrices with an all-ones row or column. Homeister previously used this function to study lower bounds for branching programs~\cite[Section~2.7]{homeister}. Our result is proven by connecting the size of every d-D circuit representing $R_n$ with the size of any arithmetic circuit for the permanent, for which a superpolynomial lower bound was recently shown~\cite[Theorem~1.1]{vpvnp}.

Taken together with other results~\cite{bcms,cc20,vdbneg}, Theorem~\ref{thm:main} suffices to make \textit{all} succinctness comparisons unconditional in the knowledge compilation map of Darwiche and Marquis~\cite[Table~3]{dm}. Some of these results were originally conditional on the polynomial hierarchy ($\mathrm{PH}$) not collapsing. We discuss the implications of Theorem~\ref{thm:main} further in Section~\ref{sec:consequences}.

\paragraph{Preliminaries}
A \emph{d-D} is a Boolean circuit over $x_1,\dots,x_N$ and the constants $0,1$, with binary AND ($\land$) and OR $(\lor)$ gates, and unary NOT ($\neg$) gates. Every AND gate $g_1\wedge g_2$ is \textit{decomposable}, meaning $\vars(g_1)\cap\vars(g_2)=\emptyset$, and every OR gate $g_1\vee g_2$ is \textit{deterministic}, meaning $g_1\wedge g_2\equiv 0$. Here, $\vars(g)$ denotes the set of variables labeling input gates in the subcircuit rooted at $g$. A \dDNNF{} is a d-D with $\neg$ applied only to variables.

A d-D is \emph{smooth} if $\vars(g_1)=\vars(g_2)$ for every OR gate $g_1\vee g_2$. Throughout, we assume without loss of generality that each input d-D is smooth and that its root $r$ satisfies $\vars(r)=\{x_1,\dots,x_N\}$. At an OR gate $g_1 \vee g_2$, for each variable $x$ occurring in $g_1$ but absent from $g_2$, we use $g_2 \wedge (x \vee \neg x)$ in place of $g_2$ at this gate, and symmetrically for variables absent from $g_1$. We add missing variables at the root in the same way. If the input size before smoothing is $s$, the equivalent smooth circuit has $O(Ns)$ gates.

An \textit{arithmetic circuit} (AC) computes a polynomial from variables and constants using addition and multiplication gates, each with two inputs. We denote by $L(p)$ the size of the smallest AC computing the polynomial $p$. The size of a Boolean or arithmetic circuit is its number of gates (including inputs).

For an $n\times n$ matrix $X=(x_{ij})$ of variables, the \textit{permanent} is the polynomial
\begin{align*}
\perm_n(X)&=\sum_{\sigma\in S_n}\prod_{i=1}^n x_{i\sigma(i)},
\end{align*}
where $S_n$ is the set of permutations of $\{1,\dots,n\}$. Each product chooses one entry from every row and, because $\sigma$ is a permutation, exactly one entry from every column. The permanent adds these products over all such choices. We use the arithmetic-circuit lower bound of~\cite[Theorem~1.1]{vpvnp}: there are constants $c_0>0$ and $n_0$ such that
\begin{equation}\label{eq:perm}
L(\perm_n)>n^{c_0(\log n)^{1/3}}\qquad\text{for all }n\ge n_0 .
\end{equation}
Thus no family of polynomial-size ACs computes the permanent.

\section{Proof of the main result}\label{sec:reduction}
\begin{proof}[Proof of Theorem~\ref{thm:main}]
Notice that $R_n(X)$ accepts exactly the matrices with an all-ones row or column. Clearly, if $R_n(X)$ admits a d-D of size $k$, then $\neg R_n(X)$ admits a d-D of size $k + 1$ (just negate the root) accepting exactly the matrices with no all-ones row and no all-ones column. Equivalently, $\neg R_n(X)$ accepts precisely the matrices where every row and every column has at least one zero. The maximum Hamming weight (number of ones) is therefore $n^2-n$, attained precisely when each row and column contains \textit{exactly} one zero. We first show how to construct a d-D accepting precisely assignments of this Hamming weight.

\begin{claim}\label{clm:top}
Given a d-D of size $s$ on $N\ge1$ variables and an integer $0\le t\le N$, we can construct in polynomial time a d-D of size $O(N^2s)$ accepting exactly its models of Hamming weight $t$.
\end{claim}

\begin{proof}[Proof of Claim~\ref{clm:top}]
Work from the inputs to the root. For each gate $g$ and each weight $0\le k\le |\vars(g)|$, build a gate $g^{[k]}$ that accepts exactly when $g$ accepts and exactly $k$ of its variables are one. For an input $x$, set $x^{[0]}=0$ and $x^{[1]}=x$. For a constant $b$, set $b^{[0]}=b$. Build the remaining gates from the corresponding child gates as follows:
\[
(a\vee b)^{[k]}=a^{[k]}\vee b^{[k]},\quad
(a\wedge b)^{[k]}=\bigvee_{i+j=k}(a^{[i]}\wedge b^{[j]}),\quad
(\neg h)^{[k]}=\neg\bigl(h^{[k]}\vee\neg E_k\bigr)
\]
where $E_k$ is a d-D testing for Hamming weight $k$ on $\vars(h)$. For the root $r$, return $r^{[t]}$. Each of the $s$ original gates results in $O(N^2)$ new gates, giving $O(N^2s)$ gates in total.
\end{proof}
Let $\theta_n=(\neg R_n)^{[n^2-n]}$. Observe that $\theta_n$ has $n!$ satisfying assignments, each corresponding to a unique permutation $\sigma \in S_n$, obtained from the zero positions of the matrix: we have that the entry $X_{ij} = 0$ if and only if $\sigma(i) = j$. To obtain the permanent, we associate a monomial with the zero positions of each assignment.

\begin{claim}\label{clm:arith}
For a Boolean function $\varphi$ on $N\ge1$ variables, define
\begin{align*}
W_{\varphi}(z)&=\sum_{\alpha:\,\varphi(\alpha)=1}
\prod_{i:\,\alpha_i=0}z_i.
\end{align*}
A d-D of size $s$ for $\varphi$ can be translated into an AC of size $O(Ns)$ computing $W_{\varphi}$.
\end{claim}

\begin{proof}[Proof of Claim~\ref{clm:arith}]
Replace $\wedge$ by $\times$, $\vee$ by $+$, and each variable input by $1$ (since $W_\varphi$ records zeros). Keep constants and translate $\neg h$ as $\prod_{i:\,x_i\in\vars(h)}(1+z_i)-W_h$. It is easy to check that the root computes $W_\varphi$. Each substitution keeps the number of gates unchanged, except at the at most $s$ negation gates, which each introduce $O(N)$ new gates. Thus, the total size is $O(Ns)$.
\end{proof}

The maximum-weight models of $\neg R_n$ have $n$ zeros among their $n^2$ entries. Applying Claim~\ref{clm:top} with $N=n^2$ and $t=n^2-n$ therefore gives a d-D of size $O(n^4(k+1))$ for $\theta_n$. Claim~\ref{clm:arith} translates it into an AC of size $O(n^6(k+1))$ computing
\[
W_{\theta_n}(z)=\sum_{\sigma\in S_n}\prod_{i=1}^n z_{i,\sigma(i)}
=\perm_n(z).
\]
Thus $L(\perm_n)\le K n^6(k+1)$ for some constant $K>0$. Set $c=c_0/2$. For all sufficiently large $n$, we have $n^{c(\log n)^{1/3}}\ge 2Kn^6$, so \eqref{eq:perm} gives
\[
k\ge \frac{L(\perm_n)}{Kn^6}-1
>2n^{c(\log n)^{1/3}}-1
\ge n^{c(\log n)^{1/3}}.\qedhere
\]
\end{proof}

\section{Consequences}\label{sec:consequences}
By considering the negation $\neg R_n$, Theorem~\ref{thm:main} additionally implies an unconditional superpolynomial separation between CNF and d-D.
\begin{corollary}\label{cor:neg-r}
The function $\neg R_n$ has a CNF with $2n$ clauses of width $n$. There is a constant $c>0$ such that, for all sufficiently large $n$, every d-D computing $\neg R_n$ has at least $n^{c(\log n)^{1/3}}$ gates.
\end{corollary}

More generally, recall again the succinctness table in the knowledge compilation map of Darwiche and Marquis~\cite[Table~3]{dm}. We give an updated version in Table~\ref{tab:succinctness}. Notice that we include an extra row and column for d-D, which was absent from the original table. All entries in the table are now unconditional.

\begin{theorem}\label{thm:table}
The results in Table~\ref{tab:succinctness} hold.
\end{theorem}
\begin{proof}
The uncoloured entries outside the d-D row and column are the existing unconditional comparisons of Darwiche and Marquis~\cite[Table~3]{dm}. For the \textcolor{red}{red} entries, Bova et al.~\cite[Proposition~7 and Theorem~9]{bcms} give a family with polynomial DNNF size and exponential d-DNNF size. The same lower bound holds for sd-DNNF. Their second family has polynomial PI size and exponential DNNF size~\cite[Proposition~11 and Theorem~12]{bcms}. Its PI representation is also a CNF and an NNF, and its DNNF lower bound applies to d-DNNF and sd-DNNF as well. The \textcolor{green!50!black}{green} entry $\mathrm{PI}\not\leq\mathrm{MODS}$ follows from \v{C}epek and Chrom\'{y}~\cite[Corollary~15]{cc20}.

For the \textcolor{blue}{blue} entries, the minimal sets of variables that suffice to make $R_n$ true are exactly the $n$ rows and $n$ columns. Since $R_n$ is monotone, its $2n$ terms are all its prime implicants. Thus its defining DNF is already in IP. It is also a DNNF. By duality, negating the terms gives all the prime implicates of $\neg R_n$, so its CNF is already in PI. Theorem~\ref{thm:main} and Corollary~\ref{cor:neg-r} give superpolynomial d-D lower bounds for $R_n$ and $\neg R_n$, respectively. Both lower bounds also hold for d-DNNF and sd-DNNF, which are subclasses of d-D.

For the \textcolor{violet}{violet} entries, Van den Broeck~\cite[Corollary~33]{vdbneg} gives functions with polynomial d-D size and superpolynomial DNNF size. The DNNF lower bound again applies to d-DNNF and sd-DNNF.

It remains to check the uncoloured entries involving d-D. Every d-DNNF is a d-D, so every language simulated by d-DNNF is also simulated by d-D. Conversely, any language that fails to simulate d-DNNF also fails to simulate d-D. These implications give all remaining entries except $\mathrm{d\text{-}D}\leq\mathrm{d\text{-}D}$, which is reflexive, and $\mathrm{NNF}\leq\mathrm{d\text{-}D}$. The latter simulation follows from applying De Morgan's law to push through negation to the variables of the circuit.
\end{proof}

\begin{table}
\centering
\footnotesize
\setlength{\tabcolsep}{2pt}
\begin{tabular}{|l|*{13}{c|}}
\hline
$\mathcal{L}$ & NNF & DNNF & d-D & d-DNNF & sd-DNNF & FBDD & OBDD & OBDD$_{<}$ & DNF & CNF & PI & IP & MODS \\ \hline
NNF & $\le$ & $\le$ & $\le$ & $\le$ & $\le$ & $\le$ & $\le$ & $\le$ & $\le$ & $\le$ & $\le$ & $\le$ & $\le$ \\ \hline
DNNF & \textcolor{red}{$\not\le$} & $\le$ & \textcolor{violet}{$\not\le$} & $\le$ & $\le$ & $\le$ & $\le$ & $\le$ & $\le$ & \textcolor{red}{$\not\le$} & \textcolor{red}{$\not\le$} & $\le$ & $\le$ \\ \hline
d-D & \textcolor{blue}{$\not\le$} & \textcolor{blue}{$\not\le$} & $\le$ & $\le$ & $\le$ & $\le$ & $\le$ & $\le$ & \textcolor{blue}{$\not\le$} & \textcolor{blue}{$\not\le$} & \textcolor{blue}{$\not\le$} & \textcolor{blue}{$\not\le$} & $\le$ \\ \hline
d-DNNF & \textcolor{red}{$\not\le$} & \textcolor{red}{$\not\le$} & \textcolor{violet}{$\not\le$} & $\le$ & $\le$ & $\le$ & $\le$ & $\le$ & \textcolor{blue}{$\not\le$} & \textcolor{red}{$\not\le$} & \textcolor{red}{$\not\le$} & \textcolor{blue}{$\not\le$} & $\le$ \\ \hline
sd-DNNF & \textcolor{red}{$\not\le$} & \textcolor{red}{$\not\le$} & \textcolor{violet}{$\not\le$} & $\le$ & $\le$ & $\le$ & $\le$ & $\le$ & \textcolor{blue}{$\not\le$} & \textcolor{red}{$\not\le$} & \textcolor{red}{$\not\le$} & \textcolor{blue}{$\not\le$} & $\le$ \\ \hline
FBDD & $\not\le$ & $\not\le$ & $\not\le$ & $\not\le$ & $\not\le$ & $\le$ & $\le$ & $\le$ & $\not\le$ & $\not\le$ & $\not\le$ & $\not\le$ & $\le$ \\ \hline
OBDD & $\not\le$ & $\not\le$ & $\not\le$ & $\not\le$ & $\not\le$ & $\not\le$ & $\le$ & $\le$ & $\not\le$ & $\not\le$ & $\not\le$ & $\not\le$ & $\le$ \\ \hline
OBDD$_{<}$ & $\not\le$ & $\not\le$ & $\not\le$ & $\not\le$ & $\not\le$ & $\not\le$ & $\not\le$ & $\le$ & $\not\le$ & $\not\le$ & $\not\le$ & $\not\le$ & $\le$ \\ \hline
DNF & $\not\le$ & $\not\le$ & $\not\le$ & $\not\le$ & $\not\le$ & $\not\le$ & $\not\le$ & $\not\le$ & $\le$ & $\not\le$ & $\not\le$ & $\le$ & $\le$ \\ \hline
CNF & $\not\le$ & $\not\le$ & $\not\le$ & $\not\le$ & $\not\le$ & $\not\le$ & $\not\le$ & $\not\le$ & $\not\le$ & $\le$ & $\le$ & $\not\le$ & $\le$ \\ \hline
PI & $\not\le$ & $\not\le$ & $\not\le$ & $\not\le$ & $\not\le$ & $\not\le$ & $\not\le$ & $\not\le$ & $\not\le$ & $\not\le$ & $\le$ & $\not\le$ & \textcolor{green!50!black}{$\not\le$} \\ \hline
IP & $\not\le$ & $\not\le$ & $\not\le$ & $\not\le$ & $\not\le$ & $\not\le$ & $\not\le$ & $\not\le$ & $\not\le$ & $\not\le$ & $\not\le$ & $\le$ & $\le$ \\ \hline
MODS & $\not\le$ & $\not\le$ & $\not\le$ & $\not\le$ & $\not\le$ & $\not\le$ & $\not\le$ & $\not\le$ & $\not\le$ & $\not\le$ & $\not\le$ & $\not\le$ & $\le$ \\ \hline
\end{tabular}
\caption{Succinctness of target compilation languages as defined by Darwiche and Marquis~\cite{dm}. For row $A$ and column $B$, $A\leq B$ means that every representation in $B$ has an equivalent representation in $A$ of polynomial size. The coloured entries, as well as all entries in the d-D row and column, are unconditional results implied either by past work or this paper. The remaining entries are from~\cite[Table~3]{dm}.}
\label{tab:succinctness}
\end{table}

\section*{AI assistance}
ChatGPT 6.2 Astra and Claude Fable 5.2 were used to assist with mathematical arguments and writing.

\bibliographystyle{plain}
\bibliography{references}

\end{document}